\documentclass[journal]{IEEEtran}
\usepackage[cmex10]{amsmath}
\usepackage{amsfonts}
\usepackage{mdwmath}
\usepackage{eqparbox}
\usepackage{xcolor}
\colorlet{shadecolor}{gray!15}
\usepackage{graphicx}
\graphicspath{{../pdf/}{../jpeg/}}
\DeclareGraphicsExtensions{.pdf,.jpeg,.png}
\usepackage{array}
\usepackage{booktabs}
\usepackage{tabularx}
\usepackage{tabulary}
\usepackage{multirow}
\usepackage{threeparttable}
\usepackage{mdwtab}
\usepackage{siunitx}
\usepackage{placeins}
\usepackage{textcomp}
\usepackage{url}
\usepackage{hyperref}

\begin{document}
\bstctlcite{IEEEexample:BSTcontrol}
\title{An Eco-Driving Approach for Connected and Automated Vehicles at Signalized Intersections Under Queue Uncertainty}
\author{Jie Han,~\IEEEmembership{Member,~IEEE,}
        Hanghang Cui,
        Arash Khalatbarisoltani,~\IEEEmembership{Member,~IEEE,}
        Hai L. Vu,~\IEEEmembership{Senior Member,~IEEE,}
        Jun Yang,~\IEEEmembership{Fellow,~IEEE}

  \thanks{This work was partially supported by the Australian Research Council (IH240100006 and DP260102497), as well as the Monash Warwick Alliance Major Research Initiative (Sustainable Mobility) grants. (\textit{Corresponding author: J. Han})}
  \thanks{J. Han and H. Vu are with the Department of Civil and Environmental Engineering, Monash University, Melbourne VIC 3800, Australia (e-mail: jie.han1@monash.edu; hai.vu@monash.edu).}
  \thanks{H. Cui and A. Khalatbarisoltani are with the Department of Mechanical and Vehicle Engineering, Chongqing University, Chongqing 400044, China (e-mail: cuihh244@163.com; arash.khalatbarisoltani@cqu.edu.cn).} 
  \thanks{J. Yang is with the Robotics and Autonomous Systems Thrust of Systems Hub, The Hong Kong University of Science and Technology (Guangzhou), Guangzhou 511453, China (e-mail: jy@hkust-gz.edu.cn).} 
  }  

\maketitle
\begin{abstract}
Residual vehicle queues at signalized intersections introduce uncertain discharge delays, limiting the effectiveness of eco-driving strategies relying solely on signal phase and timing (SPaT) information. To address this challenge, this paper proposes an eco-driving approach, termed Eco-SQD, which incorporates stochastic queue discharge predictions into a risk-aware model predictive control (MPC) framework for connected and automated vehicles (CAVs) operating in mixed traffic with human-driven vehicles (HVs). Specifically, a data-driven stochastic queue discharge (SQD) model is developed to capture heterogeneous vehicle startup delays and stochastic acceleration behavior. A rolling probabilistic prediction method is then introduced to update the distribution of remaining queue discharge time using real-time vehicle observations. The predicted distribution defines a passage constraint at a prescribed risk level, which is incorporated into variable-horizon MPC to balance energy consumption, driving comfort, and travel progress.
The SQD model is evaluated using naturalistic queue trajectories, and Eco-SQD is assessed in single- and multiple-intersection scenarios. At green onset, SQD reduces discharge-time mean absolute error (MAE) by 28.4\% and 8.2\% relative to two calibrated deterministic baselines. SQD with startup-distribution updating (SQD-w-SU) further reduces discharge-time MAE by 15.6\%. Across 100 paired trials with random ego vehicle's departure times, Eco-SQD reduces energy consumption by an average of 17.96\% relative to the intelligent driver model (IDM), with a small increase of 3.4 sec in average travel time. Furthermore, the average number of stops decreases from 5.04 to 0.66.
\end{abstract}


\IEEEpeerreviewmaketitle

\section{Introduction}
\IEEEPARstart{S}{ignalized} intersections are major sources of vehicle speed fluctuations and travel delays in urban traffic, where frequent stop-and-go and idling can significantly increase vehicle energy consumption and worsen driving comfort \cite{shahbazi2023enhancing}. Connected and automated vehicles (CAVs) offer opportunities to mitigate these inefficiencies by anticipating traffic conditions and planning motion trajectories \cite{technologies11050117}. In particular, eco-driving leverages multi-source information from intelligent transportation systems, such as signal phase and timing (SPaT) \cite{9028086}, traffic flow prediction \cite{HAN2025137596}, and road geometry \cite{10970052}, to optimize energy-efficient speed trajectories while satisfying safety, comfort, and operational constraints \cite{LI2024114025}.

Early studies on eco-driving primarily integrated SPaT information to optimize arrival times or speed trajectories. Optimization- and learning-based formulations, such as dynamic programming (DP) \cite{kamalanathsharma2013multi}, model predictive control (MPC) \cite{han2022hierarchical}, and reinforcement learning (RL) \cite{li2025safe}, have been developed for single and multiple signalized intersections. Some studies have further considered uncertain signal timings \cite{sun2020optimal} or predicted traffic conditions \cite{TANG2024119000} to improve the adaptability of speed planning. Nevertheless, fixed green windows do not guaranty immediate passage, as residual queues may continue discharging after the the green onset. Ignoring these queues can lead to infeasible or inefficient speed trajectories, motivating the inclusion of queue dynamics in eco-driving optimization \cite{dong2022predictive}.
 
Queue-aware eco-driving has been extensively investigated through queue-state estimation, traffic wave modeling, and data-driven prediction. He et al. \cite{he2015optimal} incorporated estimated queue states into a multi-stage optimal control framework through spatiotemporal constraints, while Yang et al. \cite{yang2016eco} employed kinematic-wave theory to predict queue dynamics and coordinate vehicle arrival with queue discharge. Zhai et al. \cite{zhai2022ecological} integrated shockwave-based queue-length prediction into trajectory optimization, whereas Zhang et al. \cite{zhang2022queue} employed a radial basis function neural network to estimate queue length for eco-driving across multiple signalized intersections. To account for dynamic traffic conditions, Sun et al. \cite{sun2022flow} combined traffic-flow prediction with shockwave-based queue modeling and employed the predicted queue dynamics into time-varying constraints through an extended traffic signal model. Gao et al. \cite{gao2023predictive} estimated queue discharge time using shockwave theory that was applied to receding-distance-horizon dynamic programming for urban buses, while Wang et al. \cite{wang2024eco} employed traffic-wave-based queue estimation to determine feasible speed ranges across multiple intersections. These studies demonstrate the benefits of queue-aware trajectory planning, primarily through aggregate traffic dynamics, estimated queue states, and queue-dependent passage constraints.

Beyond aggregate traffic modeling, microscopic queue discharge models explicitly characterize individual vehicle motion during queue discharge. Dong et al. \cite{dong2021enhanced} developed a deterministic queue discharge model incorporating constant startup delays and first-order acceleration response dynamics, and integrated the predicted discharge process into a hierarchical dynamic programming-MPC framework. Building upon this line of research, Hu et al. \cite{hu2026research} employed K-means clustering on naturalistic SinD trajectories to extract representative startup delays and acceleration of human-driven vehicles (HVs), which were used to construct a deterministic queue discharge model for predicting queue discharge time and dynamic trajectories in hierarchical speed and state-of-charge planning. Although these studies improved the representation of microscopic queue discharge dynamics, their models rely on prescribed or representative behavioral parameters without explicitly accounting for how heterogeneous driving behaviors shape the queue-level discharge-time distribution.

Uncertainty-aware eco-driving has also attracted increasing attention. Li et al. \cite{li2024intersection} modeled leading-vehicle startup uncertainty using naturalistic driving data and employed Gaussian-process regression (GPR) and stochastic MPC to account for uncertain acceleration behavior. Xue et al. \cite{xue2026chance} incorporated uncertainties in actuated signal timings and human-driven vehicle startup lost times into chance-constrained eco-driving. Their subsequent hierarchical framework \cite{xue2027spring} extended risk-aware trajectory planning to consecutive intersections while addressing backward shockwave propagation through spatial-domain MPC. From a prediction perspective, Lu et al. \cite{lu2026gaussian} employed GPR to directly predict the probabilistic departure time of the last queued vehicle from aggregate traffic-state features extracted from naturalistic trajectories, without explicitly modeling microscopic startup and acceleration dynamics.

Table~\ref{tab:related_work_comparison} summarizes representative queue-aware and uncertainty-aware approaches in terms of queue modeling, uncertainty characterization, prediction outputs, and control strategies. 
Despite advances in queue-aware and uncertainty-aware eco-driving, three interrelated challenges remain. First, existing stochastic approaches primarily focus on leading-vehicle behavior or cumulative startup lost time, without jointly propagating heterogeneous startup delays and acceleration uncertainty through the entire queue to predict the queue discharge-time distribution. Second, new vehicle observations become available as the queue discharges, providing information about its remaining evolution. Although online feedback and probabilistic updates have been investigated, predicting the remaining queue discharge time conditioned on these evolving observations remains insufficiently explored. Third, incorporating observation-conditioned discharge-time distributions into risk-adjusted passage constraints and variable-horizon trajectory optimization requires further investigation to balance energy efficiency, travel efficiency, and passage risk.

\begin{table*}[t]
\centering
\caption{Comparison of representative queue-aware and uncertainty-aware eco-driving approaches.}
\label{tab:related_work_comparison}
\footnotesize
\setlength{\tabcolsep}{3pt}

\begin{tabular}{@{\extracolsep{\fill}}lllllll}
\toprule
Ref. & Dataset & Queue Model & Source of Uncertainty &
Model Output & Control Strategy \\
\midrule

\cite{sun2022flow}
& OpenITS
& LWR shockwave model
& Traffic-flow prediction errors
& Queue length \& discharge time
& DP + NLP \\

\cite{dong2021enhanced}
& --
& First-order acceleration response model
& --
& Queue discharge time \& trajectory
& DP + MPC \\

\cite{hu2026research}
& SinD
& Data-driven microscopic model
& --
& Queue discharge time \& trajectory
& DP + MPC \\

\cite{li2024intersection}
& Field data
& Two-stage LV startup model
& LV startup delays
& Probabilistic LV trajectory
& MPC \\

\cite{xue2026chance}
& --
& Cumulative startup delay model
& SPaT \& HV startup delays
& Estimated queue discharge time
& CC-MPC \\

\cite{xue2027spring}
& --
& Position-dependent startup delay model
& SPaT \& HV startup delays
& Estimated queue discharge time
& MINLP+MPC \\

\midrule
\textbf{Ours}
& SinD 2.0
& Stochastic queue model
& Startup delays \& acceleration
& Probabilistic queue discharge time \& trajectory
& VH-MPC \\

\bottomrule
\multicolumn{6}{@{}p{\textwidth}@{}}{
\footnotesize\textit{Note:}
LWR: Lighthill-Whitham-Richards,
NLP: Nonlinear Programming,
MINLP: Mixed-Integer Nonlinear Programming,
CC-MPC: Chance-Constrained MPC, and
VH-MPC: Variable-Horizon MPC.
}\\
\end{tabular}
\end{table*}

To address these issues, this paper proposes Eco-SQD, a stochastic queue-aware eco-driving strategy for CAVs at signalized intersections. The framework combines stochastic queue discharge model, rolling probabilistic prediction, and risk-aware trajectory optimization. The main contributions are summarized as follows:
\begin{itemize}
    \item Stochastic queue discharge modeling: A data-driven model is developed using a field dataset to jointly characterize heterogeneous startup delays and acceleration uncertainty. These uncertainties are propagated through microscopic vehicle dynamics using Monte Carlo simulation to obtain predictive distributions of vehicle trajectories and queue discharge time.
    
    \item Rolling probabilistic queue prediction: A rolling prediction method updates vehicle states and conditions startup-time distributions on observed startup events and the continued waiting of vehicles. This incorporates evolving queue observations into the predicted distribution of remaining queue discharge time.
    
    \item Risk-aware eco-driving control: Predictive discharge-time quantiles are used to construct queue-dependent passage constraints at a prescribed risk level. These constraints are integrated into a variable-horizon MPC framework to balance energy consumption, driving comfort, and travel progress under queue uncertainty.
\end{itemize}

The remainder of this paper is organized as follows. Section~\ref{se:Vehicle_Modelling} presents the vehicle and powertrain models. Section~\ref{se:queue_modeling} develops the stochastic queue discharge model and the rolling prediction method. Section~\ref{se:eco-driving} formulates the risk-aware eco-driving optimization problem. Section~\ref{se:Results} reports the main results and findings. Section~\ref{se:conclusion} summarizes the findings and outlines future work.

\section{CAV Modeling}\label{se:Vehicle_Modelling}
This paper considers an electric CAV traveling through a corridor with multiple signalized intersections under mixed traffic conditions. The ego CAV is equipped with a vehicle-to-everything (V2X) communication module enabling real-time information acquisition from roadside infrastructure. The vehicle and powertrain parameters are listed in Table~\ref{tab:Veh_params}.

\begin{table}
\centering
\caption{Vehicle and powertrain parameters \cite{Autonomie2024}.}
\begin{tabular*}{\columnwidth}{@{\extracolsep{\fill}}lll}
\toprule
Parameter & Description & Value\\
\midrule
$m_v$ & Vehicle mass & $1414\,$kg \\ 
$i_g$ & Final drive ratio & $4.438$ \\
$\eta_g$ & Driveline efficiency & $0.90$ \\
$c_r$ & Rolling resistance coefficient & $0.015$ \\ 
$c_d$ & Drag coefficient & $0.28$ \\ 
$A_f$ & Frontal area & $2.2508\,$m$^2$ \\ 
$\rho$ & Air density & $1.1839\,$kg\,m$^{-3}$ \\ 
$r_w$ & Wheel radius & $0.284\,$m \\ 
$P_{m,\max}$ & Motor maximum power & $60\,$kW \\
$T_{m,\max}$ & Motor maximum torque & $180\,$Nm \\
$\omega_{m,\max}$ & Motor maximum speed & $10000\,$rpm \\
$Q_b$ & Battery capacity & $41 \times3600\,$As \\
$V_{nom}$ & Nominal battery voltage & $259.2\,$V \\
\bottomrule
\end{tabular*}
\label{tab:Veh_params}
\end{table}

The longitudinal vehicle dynamics are described by a point-mass model \cite{10873835}, which neglects lateral and vertical motions.
\begin{align}
m_v\dot{v} = F_{trac} - F_{res}(v,\alpha), \quad    \dot{p} = v, \quad \dot{v}=a,
\end{align}
where $m_v$ is the vehicle mass, $v$ is the speed, $a$ is the acceleration, $F_{trac}$ is the traction force at the wheel, $F_{res}$ denotes the total resistance force, $\alpha$ denotes the road grade, and $p$ is the position. The resistance force is modeled as  \cite{ehsani2018modern}
\begin{equation}
    F_{res}(v,\alpha) = c_r m_v g \cos\alpha + m_v g \sin\alpha + \tfrac{1}{2}\rho c_d A_f v^2,
\end{equation}
where $c_r$ is the rolling resistance coefficient, $g$ is the gravity acceleration, $\rho$ is the air density, $c_d$ is the aerodynamic drag coefficient, and $A_f$ is the frontal area.
The traction force at the wheel is described as
\begin{equation}
    F_{trac} = \frac{i_g \, T_m}{r_w \, \eta_g^{-\mathrm{sign}(T_m)}},
    \label{eq:force_from_torque}
\end{equation}
where $T_m$ is the motor torque, $i_g$ is the final drive ratio, $r_w$ is the wheel radius, and $\eta_g$ is the driveline efficiency. The motor electrical power $P_{elec}$ and mechanical power $P_m$ are \cite{onori2016hybrid}:
\begin{align}
      P_m = \omega_m T_m, \quad \omega_m = \frac{i_g v}{r_w}, \quad
      P_{elec} = P_m \eta_m^{-sign(P_m)},    
\end{align}
where $\omega_m$ is the motor speed and $\eta_m(\omega_m,T_m)$ represents the combined efficiency of the motor and inverter. The motor limits are
\begin{equation}
    0 \le \omega_{m} \le \omega_{{m},\max}, \qquad
    T_{{m},\min} \le T_{m} \le T_{{m},\max}.
\end{equation}

The battery is represented by an equivalent circuit model with open-circuit voltage $V_{oc}$ and internal resistance $R_b$  \cite{han2023health}.
\begin{equation}
    V_b = V_{oc}(soc) - R_b I_b, \qquad
    P_b = P_{elec} + I_b^2 R_b,    
\end{equation}
where $V_b$ denotes the battery terminal voltage, $soc$ represents the state of charge (SOC), $P_b$ is the battery electric power, and $I_b$ is the battery current. The battery SOC dynamics is \cite{onori2016hybrid}:
\begin{equation}
    \dot{soc} = -\frac{V_{oc}-\sqrt{V_{oc}^2-4 P_{elec} R_b}}{2 R_b Q_b},
\end{equation}
where $Q_b$ is the battery nominal capacity.
Battery limits are enforced as:
\begin{align}
    soc_{\min} \le soc \le soc_{\max},~
    P_{b,\min} \le P_b \le P_{b,\max},
\end{align}
where subscripts $\min$ and $\max$ denote the lower and upper bounds, respectively.

\section{Stochastic Queue Discharge Modeling}\label{se:queue_modeling}
\begin{figure*}  
    \centering
    \includegraphics[width=\linewidth]{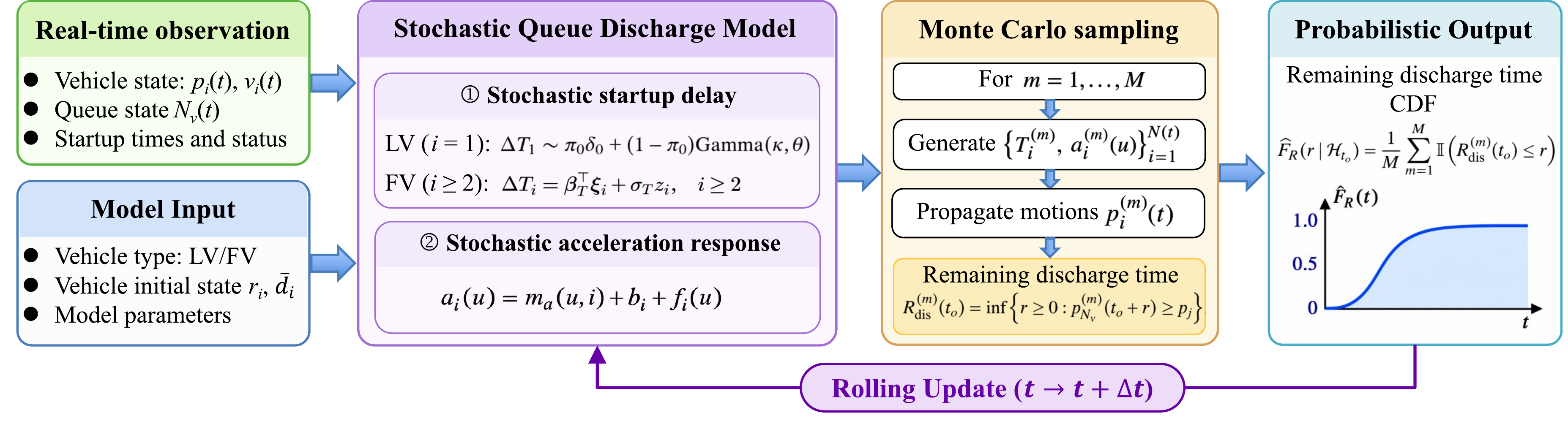}
    \caption{Illustration of the stochastic queue discharge model and rolling prediction.}
    \label{fig:queue_modeling}
\end{figure*}

To characterize the HV uncertainty during queue discharge process at signalized intersections, as shown in Fig.~\ref{fig:queue_modeling}, a two-stage stochastic queue discharge model is developed to capture vehicle startup delays and post-startup acceleration responses. The proposed model uses Monte Carlo simulation to propagate these uncertainties through vehicle dynamics subject to inter-vehicle spacing constraints, resulting in the probability distribution of queue discharge time and trajectories. A rolling probabilistic prediction method is further introduced to update the distribution using real-time vehicle observations.

\subsection{Stochastic Vehicle Startup Modeling}\label{subsec:startup}
Consider a queue of $N_v$ vehicles at a signalized intersection, indexed by $i=1,2,\ldots,N_v$. Let $T_i$ denote the startup time of vehicle $i$ relative to the onset of the green phase. Therefore, the startup delay of vehicle $i$ is defined as
\begin{equation}
\Delta T_{i} =
\begin{cases}
T_{1}& i=1,\\
T_i-T_{i-1},& i \geq 2.
\end{cases}
\label{eq:startup_delay}
\end{equation}
The startup delay $\Delta T_i$ is a random variable that captures the inherent stochasticity of driver and vehicle responses during queue discharge. The startup behaviors of a leading vehicle (LV) and the following vehicles (FVs) are modeled separately. 

For the LV, the startup delay is modeled using a hurdle-Gamma distribution to cover both zero and positive cases.
\begin{equation}
\Delta T_1 \sim \pi_0\delta_0
+ (1-\pi_0)\mathrm{Gamma}(\kappa,\theta),
\label{eq:head_startup}
\end{equation}
where $\delta_0$ denotes the Dirac probability measure at zero, $\pi_0$ represents the probability of zero startup delay, and $\kappa$ and $\theta$ are the shape and scale parameters of the Gamma distribution, respectively. The model parameters are estimated from observed startup delays, with $\pi_0$ given by the empirical proportion of zero-delay observations and $(\kappa,\theta)$ estimated via maximum likelihood using positive-delay observations.

For the FV $i$, the startup delay relative to its preceding vehicle needs to account for the influence of queue rank, initial spacing, and stochastic driver responses.
\begin{equation}
\Delta T_i =
\boldsymbol{\beta}_T^\top\boldsymbol{\xi}_i
+\sigma_T z_i, \quad 
z_i\overset{\mathrm{i.i.d.}}{\sim}\mathcal{N}(0,1),~
i \geq 2,
\label{eq:follower_startup}
\end{equation}
where $\boldsymbol{\beta}_T$ is the regression coefficient vector, and $\sigma_T$ is the standard deviation of the regression residuals. The dimensionless-normalized feature vector $\boldsymbol{\xi}_i$ is defined as
\begin{equation}
\boldsymbol{\xi}_i=[1,\ r_i,\ d_i]^\top,
\label{eq:startup_features}
\end{equation}
where $r_i$ and $d_i$ are the normalized queue rank and initial spacing between vehicle $i$ and its preceding vehicle, respectively.

\subsection{Gaussian Process-Based Acceleration Modeling}
\label{subsec:acceleration}
To characterize the stochastic acceleration response after vehicle startup, a Gaussian process-based acceleration model is developed by combining a mean acceleration with vehicle-specific and temporally correlated disturbances. Let $\tau=t-t_{g,j}-T_i \geq 0$ denote the time instant since vehicle $i$ starts moving, where $t_{g,j}$ is the green onset time of the relevant signal phase at intersection $j$. The vehicle acceleration is modeled as
\begin{equation}
a_i(\tau) =
\underbrace{m_a(\tau,i)}_{\text{Mean response}}
+
\underbrace{b_i}_{\text{Vehicle-specific effect}}
+
\underbrace{f_i(\tau)}_{\text{Temporal variation}},
\label{eq:acceleration_model}
\end{equation}
where $b_i\sim\mathcal{N}(0,\sigma_b^2)$ captures vehicle-specific acceleration variations, and $f_i(\cdot)\sim\mathcal{GP}(0,k_f)$ represents temporally correlated fluctuations, with $k_f$ being its covariance function.
The mean acceleration $m_a(\tau,i)$ is parameterized as
\begin{equation}
m_a(\tau,i)=
\sum_{k=0}^{3}\beta_{a,k}
\left(\frac{\tau}{\tau_s}\right)^k
+\beta_{a,4}r_i
\exp\left(-\frac{\tau}{\tau_r}\right),
\label{eq:mean_acc}
\end{equation}
where $\beta_{a,k}$ are regression coefficients, $\tau_s$ and $\tau_r$ denote the scaling factor for the elapsed time and the decay time constant. The first term in \eqref{eq:mean_acc} captures the general acceleration trend over time, while the second term accounts for the influence of queue rank on acceleration behavior.

Assuming that $b_i$ and $f_i(\cdot)$ are independent, the vehicle acceleration follows
$a_{i}(\cdot)\sim\mathcal{GP}(m_a(\cdot,i),K_a)$, where the covariance function $K_a$ is given by
\begin{equation}
K_a(\tau,\tau')=
\sigma_b^2+
\sigma_{\mathrm{GP}}^2
\exp\left(
-\frac{(\tau-\tau')^2}{2\ell_{\mathrm{GP}}^2}
\right),
\label{eq:acc_covariance}
\end{equation}
where $\tau$ and $\tau'$ denote two elapsed times since the startup of the same vehicle. The parameters $\sigma_b$ and $\sigma_{\mathrm{GP}}$ characterize the vehicle-specific and temporally correlated acceleration variability, respectively, while $\ell_{\mathrm{GP}}$ denotes the temporal correlation length scale. The temporal covariance is modeled using a squared-exponential kernel, i.e., $k_f(\tau,\tau')=K_a(\tau,\tau')-\sigma_b^2$.

\subsection{Rolling Probabilistic Queue Discharge Prediction}
\label{subsec:queue_prediction}
At each prediction instant $t_o\geq t_{g,j}$, the stochastic queue discharge model is updated using the available observations $\mathcal{H}_{t_o}$. For vehicles that have already started moving, the observed startup times are used to update the vehicle trajectory. For vehicles remaining stationary, the startup distributions are conditioned on $T_i>t_o-t_{g,j}$. Thus, the conditional probability of the LV startup time is
\begin{equation}
\mathbb{P}\left(
T_1>\lambda \mid T_1>t_o-t_{g,j}
\right)
=
\frac{S_\Gamma(\lambda)}
{S_\Gamma(t_o-t_{g,j})},
\quad \lambda>t_o-t_{g,j},
\label{eq:gamma_survival}
\end{equation}
where $\lambda$ denotes the elapsed time from green onset and $S_\Gamma$ is the Gamma survival function. For FVs, the Gaussian startup increments are sampled sequentially, subject to $\Delta T_i>t_o-t_{g,j}-T_{i-1}$ for vehicles that have not yet started.

The updated startup times and stochastic acceleration profiles are propagated through the vehicle dynamics. For the $m$-th Monte Carlo realization, the vehicle states are updated as
\begin{equation}
\begin{aligned}
v_{i,k}^{(m)}
=v_{i,k-1}^{(m)}+a_{i,k}^{(m)}\Delta t,\quad
p_{i,k}^{(m)}
=p_{i,k-1}^{(m)}+v_{i,k}^{(m)}\Delta t,
\end{aligned}
\label{eq:queue_propagation}
\end{equation}
where $\Delta t$ is the time step. The acceleration $a_{i,k}^{(m)} \in [a_{\min},a_{\max}]$ is sampled from the stochastic acceleration model after the vehicle startup. The vehicle speed and position are limited by $v_{i,k}^{(m)} \leq v_{\max}$ and $p_{i,k}^{(m)} \leq p_{i-1,k}^{(m)}-h_{\min}v_{i,k}^{(m)},~i \geq 2$, where $h_{\min}$ is the minimum time headway.

The remaining queue discharge time is defined as the time required for the last queued vehicle $N_v$ to cross the stop line. For the $m$-th realization, it is expressed by
\begin{equation}
R_{\mathrm{dis}}^{(m)}(t_o)
=
\inf\left\{
r\geq 0:
p_{N_v}^{(m)}(t_o+r)\geq p_j
\right\},
\label{eq:remaining_discharge}
\end{equation}
where $p_j$ denotes the stop-line position of intersection $j$ and $r$ is the time elapsed since the prediction instant $t_o$. If the queue has already cleared, then $R_{\mathrm{dis}}^{(m)}(t_o)=0$.
Using $M$ realizations, the conditional CDF of the remaining queue discharge time is approximated by
\begin{equation}
\widehat{F}_{R}(r\mid\mathcal{H}_{t_o})
=
\frac{1}{M}\sum_{m=1}^{M}
\mathbb{I}\left(
R_{\mathrm{dis}}^{(m)}(t_o)\leq r
\right),
\label{eq:rolling_discharge_cdf}
\end{equation}
where $\mathbb{I}(\cdot)$ denotes the indicator function. The resulting distribution is used to determine risk-aware passage constraints and is updated once new queue observations become available.

\subsection{Evaluation Metrics}\label{subse:metrics}
The stochastic queue discharge model is evaluated in terms of point prediction accuracy and probabilistic forecast quality. For queue event $q$, let $t_{g,q}$ and $T_{\mathrm{dis},q}^{\mathrm{obs}}$ denote the absolute green-onset time and the observed queue discharge time, respectively. At each prediction instant $t_o<T_{\mathrm{dis},q}^{\mathrm{obs}}$, the observed remaining discharge time is $y_{q,t_o}=T_{\mathrm{dis},q}^{\mathrm{obs}}-t_o$, and the corresponding predictive samples are denoted by $R_{\mathrm{dis},q,t_o}^{(m)}$. The point prediction is defined as $\hat y_{q,t_o}=M^{-1}\sum_{m=1}^{M}R_{\mathrm{dis},q,t_o}^{(m)}$, with the prediction error $e_{q,t_o}=\hat y_{q,t_o}-y_{q,t_o}$.

To give equal weight to different queue lengths, prediction errors are aggregated first within each queue and then across all queues. Let $\mathcal{T}_q$ denote the set of prediction instants for queue $q$, and $Q$ represent the total number of evaluated queues. For any value $z$, the aggregation operator is defined as
\begin{equation}
\mathcal{A}(z)=\frac{1}{Q}\sum_{q=1}^{Q}\frac{1}{|\mathcal{T}_q|}\sum_{t_o\in\mathcal{T}_q}z_{q,t_o}.
\label{eq:queue_metric_average}
\end{equation}

Point prediction accuracy is quantified using mean absolute error (MAE), root mean squared error (RMSE), and bias:
\begin{equation}
\begin{aligned}
\mathrm{MAE}=\mathcal{A}(|e|),\quad
\mathrm{RMSE}=\sqrt{\mathcal{A}(e^2)},\quad
\mathrm{Bias}=\mathcal{A}(e).
\end{aligned}
\label{eq:queue_mae}
\end{equation}

The continuous ranked probability score (CRPS) is used to assess probabilistic prediction performance. Given $M$ predictive samples, the empirical CRPS is calculated as
\begin{equation}
\begin{aligned}
\mathrm{CRPS}_{q,t_o}
={}&\frac{1}{M}\sum_{m=1}^{M}|R_{\mathrm{dis},q,t_o}^{(m)}-y_{q,t_o}|\\
&-\frac{1}{2M^2}\sum_{m=1}^{M}\sum_{n=1}^{M}|R_{\mathrm{dis},q,t_o}^{(m)}-R_{\mathrm{dis},q,t_o}^{(n)}|.
\end{aligned}
\label{eq:queue_crps}
\end{equation}

The overall CRPS is computed as $\mathcal{A}(\mathrm{CRPS})$. The quality of the nominal 95\% prediction intervals is assessed using empirical coverage and mean interval width:
\begin{equation}
\begin{aligned}
    \mathrm{Coverage}&=100\mathcal{A}(\mathbb{I}\{L\leq y\leq U\})\%,\\
    \mathrm{Width}&=\mathcal{A}(U-L),
\end{aligned}
\end{equation}
where $L$ and $U$ denote the 2.5th and 97.5th percentiles of the predictive samples, respectively, and $\mathbb{I}\{\cdot\}$ is the indicator function. For the green-onset evaluation, predictions are generated at $\mathcal{T}_q=\{t_{g,q}\}$. For the online evaluation, both methods are evaluated at the same prediction instants $t_o=t_{g,q}+k\Delta t_o$, where $\Delta t_o=1$~s and $k=1,2,\ldots$, subject to $t_o<T_{\mathrm{dis},q}^{\mathrm{obs}}$.

\section{Stochastic Queue-Aware Eco-Driving Approach}\label{se:eco-driving}
\begin{figure*}  
    \centering
    \includegraphics[width=\linewidth]{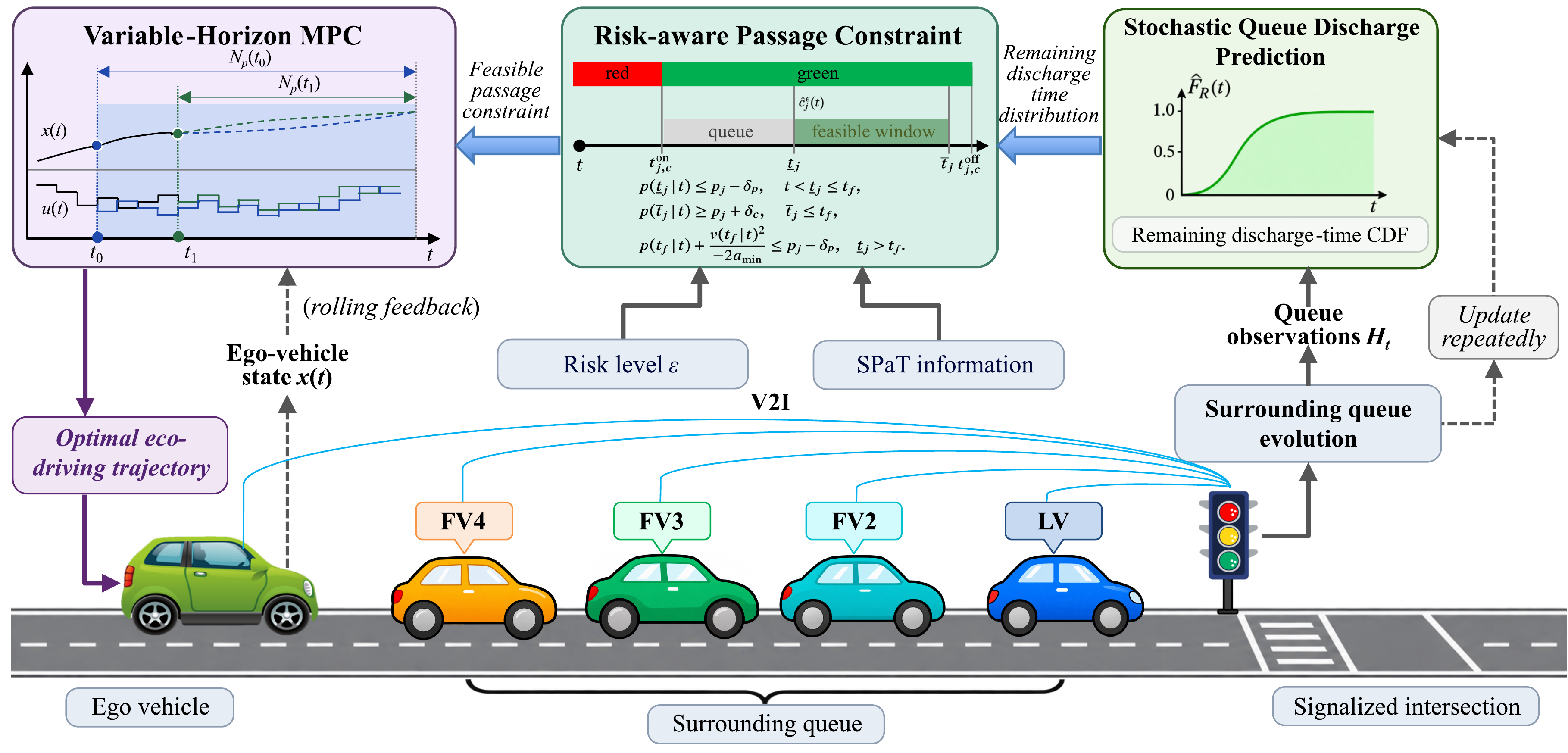}
    \caption{The proposed stochastic queue-aware eco-driving approach.}
    \label{fig:eco-driving}
\end{figure*}

As illustrated in Fig.~\ref{fig:eco-driving}, a stochastic queue-aware eco-driving strategy for CAVs approaching signalized intersections is proposed. The predicted remaining discharge-time distribution is combined with SPaT information to construct risk-aware passage constraint, which are subsequently incorporated into a variable-horizon MPC framework to optimize vehicle energy consumption, driving comfort, and travel progress.

\subsection{Risk-aware Passage Constraints}
\label{subsec:rq_windows}
At each control instant $t$, the queue state at intersection $j$ is updated using the observed vehicle states $\mathcal H_t$. The SPaT at intersection $j$ is specified by the green, yellow, and red durations $T_{g,j}$, $T_{y,j}$, and $T_{r,j}$, along with a green-onset time $t_j^0$. The elapsed time within a signal cycle is $\phi_j(t)=\operatorname{mod}(t-t_j^0,T_{c,j})$, where $T_{c,j}$ is the signal cycle length.

Based on the stochastic queue discharge model developed in Section~\ref{se:queue_modeling},
the absolute queue discharge time at intersection $j$ is then
\begin{equation}
T_{\text{dis},j}(t)=
\begin{cases}
t+R_{\text{dis},j}(t), & \phi_j(t)<T_{g,j}+T_{y,j},\\
t+T_{c,j}-\phi_j(t)+R_{\text{dis},j}(t), & \phi_j(t)\geq T_{g,j}+T_{y,j},
\end{cases}
\label{eq:rq_absolute_discharge}
\end{equation}
where $R_{\text{dis},j}(t)$ is the remaining queue discharge time predicted at time $t$.
To control the risk of arriving at the stop line before queue clearance, the planned crossing time $t_j^{\mathrm{pass}}$ is subject to
\begin{equation}
\mathbb P\!\left(R_{\text{dis},j}(t)>t_j^{\mathrm{pass}}-t\mid\mathcal H_t\right)
\leq\epsilon,
\quad 0\leq \epsilon \leq1.
\label{eq:rq_chance}
\end{equation}
where $\epsilon$ is the allowable risk level. 
Using $M$ Monte Carlo samples, the risk-aware queue discharge time $\hat c_j^\epsilon(t)$ is estimated as
\begin{equation}
\hat c_j^\epsilon(t)
=t+\widehat Q_{1-\epsilon}
\!\left(\{R_{\text{dis},j}^{(m)}(t)\}_{m=1}^{M}\right),
\label{eq:rq_boundary}
\end{equation}
where $\widehat Q_{1-\epsilon}$ denotes the empirical $(1-\epsilon)$-quantile.

Combining the scheduled signal timing with the risk-aware queue discharge time, the admissible passage window for the $c$-th signal cycle is defined as
\begin{equation}
\mathcal{W}_{j,c}^{\epsilon}(t)
=
\left[
\max\{t,t_{j,c}^{\mathrm{on}},\hat c_j^\epsilon(t)\},
t_{j,c}^{\mathrm{off}}-\delta_t
\right],
\label{eq:rq_candidate}
\end{equation}
where $t_{j,c}^{\mathrm{on}}$ and $t_{j,c}^{\mathrm{off}}$ denote the beginning and end of the scheduled green interval, respectively, and $\delta_t$ is a prescribed time margin.
A dynamically reachable passage window $\mathcal{W}_{j}^{\epsilon}=[\underline{t}_j,\overline{t}_j]$ is selected to formulate the subsequent MPC problem.

\subsection{Variable-Horizon Eco-Driving Optimization}
\label{subsec:rq_ocp}
The risk-aware passage window is incorporated into an MPC framework for energy-efficient vehicle trajectory optimization. The objective is to enhance energy efficiency and driving comfort, while ensuring safe and efficient passage through signalized intersections. The state and control variables are defined as $\mathbf{x}_k=[p_k,v_k,soc_k]^\top$ and $\mathbf{u}_k = a_k$, respectively, where $p_k$, $v_k$, and $soc_k$ are the position, speed, and battery SOC of the ego vehicle. The state dynamics are discretized over a prediction horizon of $N_p$ intervals with control step $\Delta t$:
\begin{equation}
\begin{aligned}
p_{k+1}&=p_{k}+v_{k}\Delta t+\tfrac12 a_{k}\Delta t^2,\\
v_{k+1}&=v_{k}+a_{k}\Delta t,\\
soc_{k+1}&=soc_{k}+\dot{soc}_k\Delta t,
\end{aligned}
\label{eq:eco_mpc_dynamics}
\end{equation}
where $k = 0,\ldots,N_p$. The initial states are constrained to the current vehicle observations at time $t$: 
\begin{equation}
    \mathbf{x}_0=[p(t),v(t),soc(t)]^\top.
\label{eq:eco_mpc_initial_state}
\end{equation}

The objective function is designed to balance energy consumption, ride comfort, and travel progress:
\begin{equation}
\begin{aligned}
J={}\sum_{k=0}^{N_p-1}
\Big(
w_e P_{b,k}\Delta t
+w_a a_k^2
+w_j(a_{k+1}-a_k)^2
\Big)
-w_p p_{N_p},
\end{aligned}
\label{eq:eco_mpc_objective1}
\end{equation}
where $w_e$, $w_a$, $w_j$, and $w_p$ are weights for battery energy consumption, acceleration magnitude, jerk, and travel progress, respectively. The state and control constraints are:
\begin{equation}
\begin{aligned}
0\leq v_k&\leq v_{\max},\\
soc_{\min}\leq soc_k&\leq soc_{\max},\\
a_{\min}\leq a_k&\leq a_{\max},
\end{aligned}
\label{eq:eco_mpc_constraints1}
\end{equation}
where $v_{\max}$ is the road speed limit, $soc_{\min}$ and $soc_{\max}$ are the minimum and maximum battery SOC, and $a_{\min}$ and $a_{\max}$ are the minimum and maximum acceleration.

To accommodate the selected passage window, the prediction horizon is adaptively adjusted according to its closing time:
\begin{equation}
N_p(t)=\operatorname{clip}\left(
\left\lceil\frac{\overline{t}_j-t}{\Delta t}\right\rceil,
N_{\min},N_{\max}
\right),
\label{eq:rq_horizon}
\end{equation}
where $N_{\min}$ and $N_{\max}$ denote the minimum and maximum prediction horizons, respectively.
The selected passage window $\mathcal{W}_{j,c}^{\epsilon}$ is translated into position constraints to regulate the ego vehicle crossing behavior. Specifically, the ego vehicle must remain upstream of the stop line before the window opens and complete its passage before the window closes:
\begin{subequations}
\label{eq:rq_position_constraints}
\begin{align}
p(\underline{t}_j|t)&\leq p_j-\delta_p, && t<\underline{t}_j\leq t_f,
\label{eq:rq_opening}\\
p(\overline{t}_j|t)&\geq p_j+\delta_c, && \overline{t}_j\leq t_f,
\label{eq:rq_closing}\\
p(t_f|t)+\frac{v(t_f|t)^{2}}{-2 a_{\min}} &\leq p_j-\delta_p, && \underline{t}_j>t_f,
\label{eq:rq_stopping}
\end{align}
\end{subequations}
where $t_f=t+N_p(t)\Delta t$ denotes the end of MPC prediction horizon, $\delta_p$ and $\delta_c$ are the distance margins before and after crossing the stop line, respectively. Constraints \eqref{eq:rq_opening} and \eqref{eq:rq_closing} enforce passage within the selected window, while constraint \eqref{eq:rq_stopping} ensures sufficient terminal braking distance.

Accordingly, the stochastic queue-aware eco-driving (SQA-ED) problem is formulated as
\begin{equation}
\begin{aligned}
\min_{\textbf{x}(t),\textbf{u}(t)}\quad &J\\
\mathrm{s.t.}\quad & \eqref{eq:eco_mpc_dynamics},\eqref{eq:eco_mpc_initial_state},\eqref{eq:eco_mpc_constraints1},\eqref{eq:rq_position_constraints}.
\end{aligned}
\label{eq:rq_complete_ocp}
\end{equation}

At each control step, the queue discharge distribution and risk-aware passage windows are updated using the latest traffic observations. The resulting nonlinear optimization problem is solved using IPOPT through CasADi \cite{Andersson2019}.

\section{Results and Discussion}\label{se:Results}
\subsection{Queue Discharge Characteristics and Model Calibration}\label{subse:queue_model}
A queue-event dataset is extracted from SinD 2.0 using vehicle trajectories recorded at signalized intersections in Tianjin, Chongqing (NR), and Xi'an \cite{9921959,sindv2_2026}. As listed in Table \ref{tab:split}, the dataset contains 294 queue events and 705 vehicle trajectories. Herein, 189 queue events are used for model calibration and the remaining 105 for performance evaluation.

\subsubsection{Startup Delay Model}
\begin{figure}[t]
    \centering
    \includegraphics[scale=1]{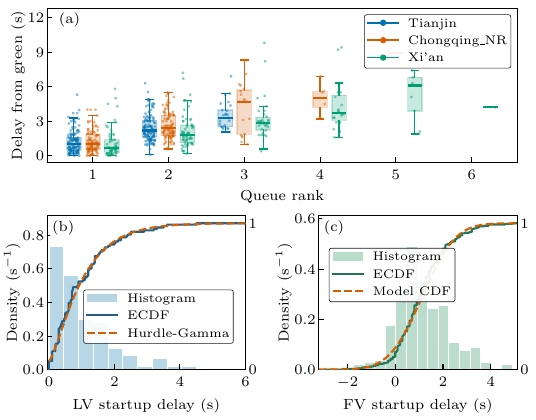}
    \caption{Queue startup statistics:
    (a) cumulative startup delays from green onset over the full dataset;
    (b) training LV startup delays, with the fitted hurdle-Gamma CDF; and
    (c) training relative FV startup delays, with the average conditional-normal model CDF.}
    \label{fig:queue_startup_delays}
\end{figure}

Fig.~\ref{fig:queue_startup_delays}(a) shows the cumulative startup delays across different queue ranks, with the mean increasing from 1.20 to 4.44~s over the first four ranks. Fig.~\ref{fig:queue_startup_delays}(b) and (c) present the empirical distributions of LV and relative FV startup delays, respectively. Notably, 8.7\% of the relative FV startup delays are negative, indicating nonsequential startup behavior. 
The calibrated parameters of the LV startup model are $\pi_0=0.058$, $\kappa=1.447$, and $\theta=0.731$~s. For the FV startup model, the ridge regression coefficient is $\boldsymbol{\beta}_T=[1.050,0.279,-0.091]^\top$~s, with a residual standard deviation of $\sigma_T=1.086$~s.

\subsubsection{Acceleration Model}
\begin{figure}[t]
    \centering
    \includegraphics[scale=1]{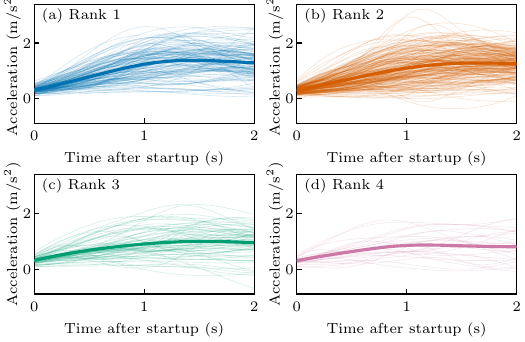}
    \caption{Post-startup acceleration profiles by queue rank.} 
    \label{fig:queue_acceleration}
\end{figure}

Fig.~\ref{fig:queue_acceleration} shows the post-startup acceleration profiles for the first four queue ranks. The mean acceleration profiles differ across queue ranks, while substantial intervehicle variability is observed at each rank. The mean acceleration coefficients are identified using ridge regression, yielding $\boldsymbol{\beta}_a=[1.135,-0.010,-0.468,0.105,-0.361]^\top$~$\mathrm{m/s^2}$. The vehicle-specific offsets are estimated from the regression
residual $\sigma_b=0.304~\mathrm{m/s^2}$. After removing these offsets, the GP hyperparameters are identified by maximizing the marginal likelihood of the temporal residuals, yielding $\sigma_{\mathrm{GP}}=0.447~\mathrm{m/s^2}$ and $\ell_{\mathrm{GP}}=0.531$~s.

\begin{table}[t]
\centering
\caption{Queue dataset extracted from SinD 2.0.}
\label{tab:split}
\begin{tabular*}{\columnwidth}{@{\extracolsep{\fill}}lccccc}
\toprule
\multirow{2}{*}{Dataset} & \multicolumn{4}{c}{Queue events} & \multirow{2}{*}{\shortstack{Vehicles\\trajectory}} \\
\cmidrule(lr){2-5}
 & Tianjin & Chongqing\_NR & Xi'an & Total & \\
\midrule
Training         & 74  & 74  & 41 & 189 & 455 \\
Test             & 54  & 29  & 22 & 105 & 250 \\
\midrule
Total            & 128 & 103 & 63 & 294 & 705 \\
\bottomrule
\end{tabular*}
\end{table}

\subsection{Queue-Discharge Prediction Accuracy}\label{subsec:queue_prediction_results}

\subsubsection{Prediction at Green Onset}
\begin{figure}[t]
    \centering
    \includegraphics[width=\columnwidth]{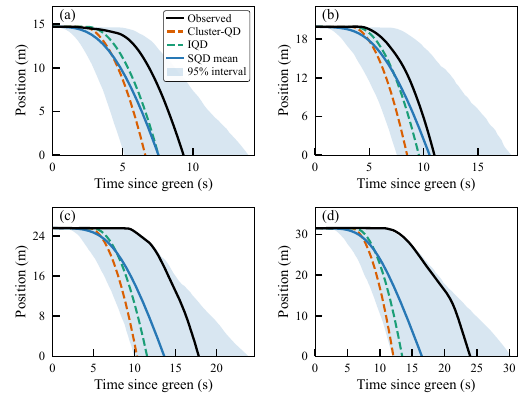}
    \caption{Queue-tail trajectory predictions at green onset for (a) 2-vehicle, (b) 3-vehicle, (c) 4-vehicle, and (d) 5-vehicle queues. Position denotes the vehicle distance upstream of the stop line. IQD model \cite{dong2021enhanced} and Cluster-QD model \cite{hu2026research} produce deterministic predictions.}
    \label{fig:green_onset_queue_comparison}
\end{figure}

The proposed stochastic queue discharge (SQD) model is compared at green onset against the improved queue discharge (IQD) model~\cite{dong2021enhanced} and the k-means clustering-based queue discharge (Cluster-QD) model~\cite{hu2026research}. All methods use the same training data, initial queue geometry, and speed limit. Fig.~\ref{fig:green_onset_queue_comparison} compares the predicted queue-tail trajectories for queues with two to five vehicles. The two baselines generally underestimate queue discharge time, particularly for longer queues. The SQD model reduces this bias and provides prediction intervals that characterize uncertainty in queue evolution.
As shown in Table~\ref{tab:green_onset_queue_accuracy}, the SQD model achieves an MAE of 1.499~s, representing reductions of 28.4\% and 8.2\% relative to Cluster-QD and IQD models, respectively. Its lowest RMSE and bias indicate more accurate point predictions. The SQD model also achieves the lowest CRPS, indicating better probabilistic prediction performance.

\begin{table}[t]
\centering
\caption{The prediction accuracy of queue discharge model at green onset.}
\label{tab:green_onset_queue_accuracy}
\begin{tabular*}{\columnwidth}{@{\extracolsep{\fill}}lcccc}
\toprule
Method & MAE (s) & RMSE (s) & Bias (s) & CRPS (s) \\
\midrule
Cluster-QD model & 2.094 & 3.069 & -1.991 & 2.094 \\
IQD model & 1.634 & 2.491 & -1.042 & 1.634 \\
SQD model & 1.499 & 1.928 & -0.064 & 1.025 \\
\bottomrule
\end{tabular*}
\end{table}

\subsubsection{Rolling Probabilistic Prediction}
\begin{figure}[t]
    \centering
    \includegraphics[width=\columnwidth]{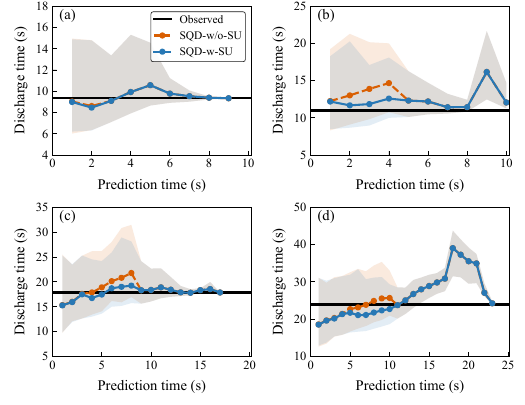}
    \caption{Online queue discharge time predictions for (a) 2-vehicle, (b) 3-vehicle, (c) 4-vehicle, and (d) 5-vehicle queues. Both predictors update vehicle states and only SQD-w-SU conditions the startup distribution. Prediction time and discharge time are measured from green onset. Shaded regions show 95\% prediction intervals.}
    \label{fig:startup_update_examples}
\end{figure}

To assess the contribution of startup-distribution updating, SQD-w/o-SU and SQD-w-SU are compared using identical vehicle-state observations and stochastic acceleration models. Fig.~\ref{fig:startup_update_examples} shows representative online predictions for queues of different lengths. SQD-w-SU provides more accurate predictions during the early discharge stages, particularly for the 3- and 4-vehicle queues. As vehicle startup times become available, startup uncertainty gradually diminishes and the predictions of both methods converge. However, prediction fluctuations remain in some cases, particularly in Fig.~\ref{fig:startup_update_examples}(b) and (d), suggesting limitations in predicting subsequent vehicle motion.
As reported in Table~\ref{tab:startup_update_accuracy}, SQD-w-SU reduces MAE, RMSE, and CRPS by 15.6\%, 13.3\%, and 12.8\%, respectively. The mean width of the 95\% prediction intervals decreases from 3.717 to 3.491~s, while empirical coverage increases slightly from 85.55\% to 86.00\%. These results demonstrate that startup-distribution updating improves both point prediction accuracy and probabilistic forecast quality. Nevertheless, the empirical coverage remains below the nominal level, indicating space for further improvement in uncertainty calibration.

\begin{table}[t]
\centering
\caption{The prediction accuracy of queue discharge model with and without online startup-distribution updates.}
\label{tab:startup_update_accuracy}
\footnotesize
\setlength{\tabcolsep}{2pt}
\begin{tabular*}{\columnwidth}{@{\extracolsep{\fill}}lccccc}
\toprule
Method & MAE (s)& RMSE (s) & CRPS (s) & Coverage (\%) & Width (s) \\
\midrule
SQD-w/o-SU & 0.769 & 1.328 & 0.492 & 85.55 & 3.717 \\
SQD-w-SU & 0.649 & 1.152 & 0.429 & 86.00 & 3.491 \\
\bottomrule
\end{tabular*}
\end{table}

\subsection{Simulation Setup and Evaluation Scenarios}\label{se:Simulation_setup}
The proposed Eco-SQD approach is evaluated using a SUMO-Python co-simulation platform to assess energy efficiency, travel performance, and driving comfort under uncertain queue discharge. Two single-lane scenarios are considered: a 700-m corridor with one signalized intersection and a 3700-m corridor with seven signalized intersections. The speed limit is 50~km/h. Table~\ref{tab:signal_timing} summarizes the signal locations, SPaT parameters, and green onset times. Signal S1 is used in the single-intersection scenario.

Background vehicles are generated using shifted exponential time headways with a minimum time headway of 2~s. Two traffic flow levels, 720 and 1440~veh/h, are considered, corresponding to mean time headways of 5 and 2.5~s, respectively.  Background vehicle motion is controlled by the intelligent driver model (IDM), while real-world queue discharge trajectories from the SinD dataset are randomly replayed after green onset to reproduce stochastic queue discharge behavior.

Six control strategies are considered for performance comparison:
\textbf{IDM:} A conventional car-following strategy implemented in SUMO, serving as the baseline.
\textbf{MPC-ACC:} An MPC-based adaptive cruise control strategy that predicts the preceding vehicle's motion under a constant-speed assumption and incorporates a minimum time-headway constraint.
\textbf{SPaT-only:} A signal-aware eco-driving strategy that optimizes the vehicle trajectory using fixed SPaT information.
\textbf{Eco-IQD:} An eco-driving strategy that uses the improved queue discharge model of Dong et al. \cite{dong2021enhanced} to construct queue-dependent passage constraints.
\textbf{Eco-Cluster-QD:} An eco-driving strategy that uses the clustering-based queue discharge model of Hu et al. \cite{hu2026research} to construct queue-dependent passage constraints.
\textbf{Eco-SQD:} The proposed eco-driving strategy uses rolling stochastic queue discharge predictions to update risk-aware passage constraints.
Eco-IQD, Eco-Cluster-QD, and Eco-SQD differ only in their queue models and use the same objective function and weightings, constraint formulation, and prediction-horizon settings.

\begin{table}
\centering
\caption{Signal locations and SPaT parameters.}
\label{tab:signal_timing}
\small
\setlength{\tabcolsep}{3pt}
\begin{tabular*}{\columnwidth}{@{\extracolsep{\fill}}ccccccc}
\toprule
Signal & Location & \multicolumn{3}{c}{Phase duration (s)} & Cycle & Onset \\
\cmidrule(lr){3-5}
$j$ & $p_j$ (m) & $T_{g,j}$ & $T_{y,j}$ & $T_{r,j}$ & $T_{c,j}$ (s) & $t_j^0$ (s) \\
\midrule
1 & 460 & 32 & 3 & 25 & 60 & 45 \\
2 & 1060 & 47 & 3 & 50 & 100 & 60 \\
3 & 1600 & 37 & 3 & 35 & 75 & 35 \\
4 & 2300 & 27 & 3 & 20 & 50 & 35 \\
5 & 2900 & 32 & 3 & 25 & 60 & 45 \\
6 & 3300 & 52 & 3 & 20 & 75 & 30 \\
7 & 3500 & 57 & 3 & 40 & 100 & 70 \\
\bottomrule
\end{tabular*}
\end{table}

\subsection{Risk Sensitivity Analysis at a Single Signalized Intersection}\label{subsec:risk_sensitivity}
\begin{figure*}
\centering
\includegraphics[scale=1]{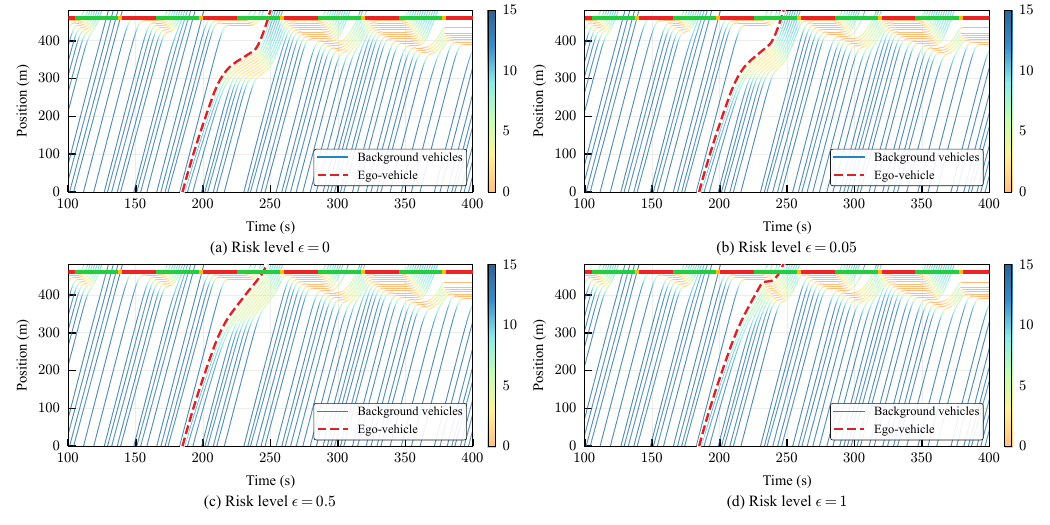}
\caption{Single-intersection vehicle trajectories under unsaturated traffic flow of 720~veh/h with different risk levels: (a) $\epsilon=0$; (b) $\epsilon=0.05$; (c) $\epsilon=0.5$; and (d) $\epsilon=1$.}
\label{fig:single_risk_720}
\end{figure*}

\begin{figure*}
\centering
\includegraphics[scale=1]{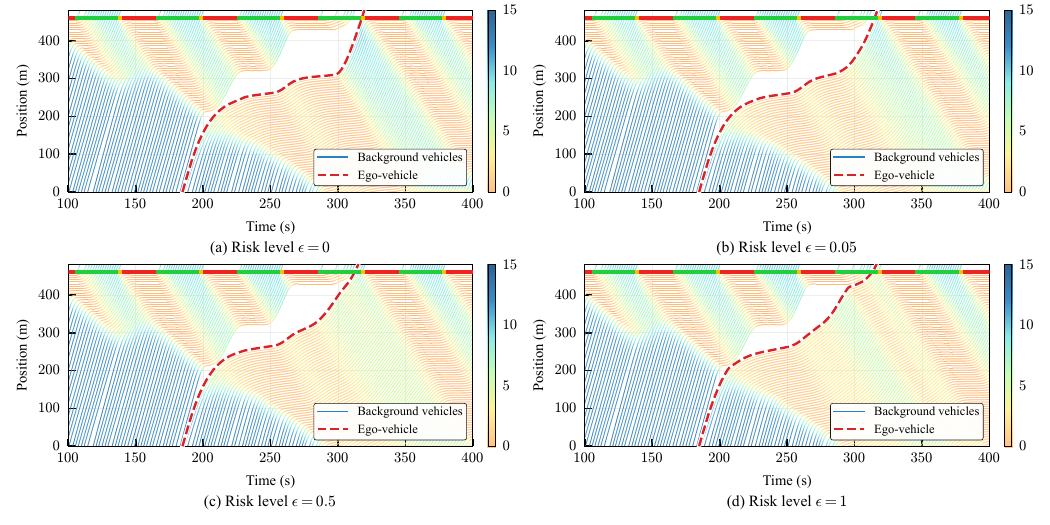}
\caption{Single-intersection vehicle trajectories under saturated traffic flow of 1440~veh/h with different risk levels: (a) $\epsilon=0$; (b) $\epsilon=0.05$; (c) $\epsilon=0.5$; and (d) $\epsilon=1$.}
\label{fig:single_risk_1440}
\end{figure*}

Figs.~\ref{fig:single_risk_720} and~\ref{fig:single_risk_1440} illustrate the vehicle trajectories under different risk levels in unsaturated (720~veh/h) and saturated (1440~veh/h) traffic conditions, respectively. Under unsaturated conditions, shorter queues allow the ego vehicle to approach and cross the intersection with few interruptions. In contrast, saturated traffic conditions result in longer queues and prolonged low-speed operation, limiting the flexibility of ego-vehicle trajectory optimization. As the risk level increases, the predicted queue discharge time becomes less conservative, allowing the controller to exploit earlier passage opportunities. However, the resulting vehicle trajectories also depend on actual queue evolution and subsequent rolling updates, leading to different acceleration and deceleration situations.

Table~\ref{tab:risk_sensitivity} summarizes the energy consumption and travel performance under different risk levels. As the risk level $\epsilon$ increases from 0 to 0.5, the ego vehicle's energy consumption decreases by 6.36\% and 2.37\% under unsaturated and saturated traffic conditions, respectively, and the corresponding travel times decrease by 1.6 and 3.2~s. However, compared with $\epsilon=0.5$, the energy consumption at $\epsilon=1$ increases by 4.58\% and 9.19\%, respectively, with no improvement in travel efficiency. Notably, a stop occurs at $\epsilon=1$ under unsaturated conditions, while saturated traffic conditions lead to more persistent low-speed operations due to longer queues. These findings indicate that a moderate relaxation of the risk constraint can improve energy efficiency by enabling earlier passage opportunities, while an excessively permissive setting may introduce additional speed adjustments in response to actual queue dynamics. Consequently, the relationship between risk level and energy consumption is nonmonotonic, emphasizing the importance of balancing passage opportunities against queue discharge uncertainty.

\begin{table}
\centering
\caption{Energy consumption and travel performance under different risk levels at the single signalized intersection.}
\label{tab:risk_sensitivity}
\setlength{\tabcolsep}{4pt}
\begin{tabular*}{\columnwidth}{@{\extracolsep{\fill}}cccccc}
\toprule
Traffic flow& $\epsilon$ & Net Energy (kJ) & Time (s) & Stops & Stopped (s) \\
\midrule
\multirow{4}{*}{720  (veh/h)}
& 0    & 270.47 & 81.4 & 0 & 0.0 \\
& 0.05 & 259.74 & 79.8 & 0 & 0.0 \\
& 0.5  & 253.26 & 79.8 & 0 & 0.0 \\
& 1    & 264.85 & 79.8 & 1 & 1.2 \\
\midrule
\multirow{4}{*}{1440  (veh/h)}
& 0    & 282.38 & 150.9 & 0 & 0.0 \\
& 0.05 & 277.92 & 148.9 & 0 & 0.0 \\
& 0.5  & 275.69 & 147.7 & 0 & 0.0 \\
& 1    & 301.03 & 148.7 & 0 & 0.0 \\
\bottomrule
\end{tabular*}
\end{table}

\subsection{Eco-Driving Performance at Multiple Signalized Intersections}\label{subsec:multi_intersection}
\begin{figure}
\centering
\includegraphics[scale=1]{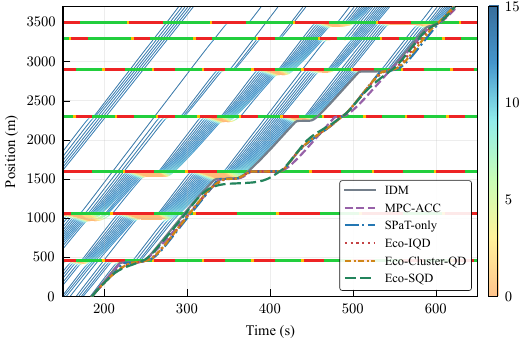}
\caption{Ego-vehicle trajectories of six control strategies under multiple signalized intersection scenario.}
\label{fig:multi_trajectory}
\end{figure}

To evaluate the performance of the proposed approach in a more complex urban scenario, six control strategies are compared along a corridor containing seven signalized intersections. Fig.~\ref{fig:multi_trajectory} illustrates the trajectories of the ego vehicle for a representative trip, while Table~\ref{tab:multi_performance} summarizes the performance metrics. 
With deterministic queue predictions incorporated, the energy savings relative to the conventional IDM increase from 3.98\% for the SPaT-only strategy to 5.82\% for Eco-IQD strategy and 7.16\% for Eco-Cluster-QD strategy. 
The proposed Eco-SQD strategy achieves the largest energy saving of 9.38\%, corresponding to further reductions of 3.78\% and 2.39\% relative to Eco-IQD and Eco-Cluster-QD strategies, respectively. Moreover, Eco-SQD strategy completes the trip without stopping, whereas the two deterministic queue-aware strategies require two and three stops, respectively. Eco-SQD strategy also achieves the lowest acceleration RMS of 0.397~m/s$^2$, while maintaining a comparable travel time of 437.6~s. Since the three queue-aware strategies share the same controller settings, these results demonstrate the additional benefit of the proposed stochastic queue discharge model.

\begin{table*}
\centering
\caption{Performance comparison of six control strategies under multiple signalized intersection scenario.}
\label{tab:multi_performance}
\begin{tabular*}{\textwidth}{@{\extracolsep{\fill}}lccccccc}
\toprule
Method & Net energy (kJ)& Saving vs. IDM (\%)& Travel time (s) & Stops & Stopped time (s) & Accel. RMS (m/s$^2$) & Calculation time (ms) \\
\midrule
IDM & 1569.96 & --- & 435.9 & 4 & 62.1 & 0.595 & --- \\
MPC-ACC & 1494.58 & 4.80 & 440.2 & 4 & 51.7 & 0.537 & 74.88 \\
SPaT-only & 1507.46 & 3.98 & 436.1 & 3 & 51.1 & 0.567 & 229.76 \\
Eco-IQD & 1478.54 & 5.82 & 437.9 & 2 & 36.3 & 0.515 & 347.93 \\
Eco-Cluster-QD & 1457.52 & 7.16 & 436.1 & 3 & 38.7 & 0.512 & 300.38 \\
Eco-SQD & 1422.68 & 9.38 & 437.6 & 0 & 0.0 & 0.397 & 342.99 \\
\bottomrule
\end{tabular*}
\end{table*}

\begin{figure}
\centering
\includegraphics[scale=1]{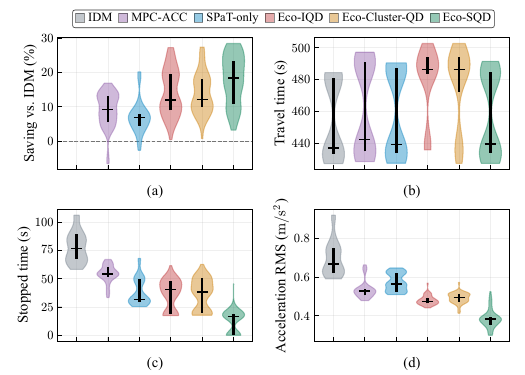}
\caption{Performance distributions over 100 trials with random ego-vehicle departure times: (a) energy savings relative to IDM; (b) travel time; (c) stopped time; and (d) acceleration RMS.}
\label{fig:multi_boxplot}
\end{figure}

To further evaluate the performance of the proposed Eco-SQD strategy under varying traffic conditions, 100 paired trials with random ego-vehicle departure times are conducted. Table~\ref{tab:multi_statistics} summarizes the performance statistics, while Fig.~\ref{fig:multi_boxplot} shows the distributions of five performance metrics. Eco-SQD achieves the lowest mean energy consumption of 1434.2~kJ, corresponding to an average energy saving of 17.96\% relative to IDM. Compared with the two queue-aware baselines, Eco-IQD and Eco-Cluster-QD, Eco-SQD further reduces mean energy consumption by 4.39\% and 4.74\%, respectively, demonstrating the additional energy-saving potential of stochastic queue discharge prediction. The energy savings are accompanied by substantial improvements in stopping behavior. Eco-SQD reduces the mean stopped time from 78.0~s under IDM to 12.3~s, representing an 84.2\% reduction. Compared with Eco-IQD and Eco-Cluster-QD, the mean stopped time is further reduced by approximately 66\%. Notably, Eco-SQD completes 35 of the 100 trials without stopping, whereas all other strategies require at least one stop in every trial. Meanwhile, its mean travel time is 457.7~s, only 3.4~s longer than IDM but 22.2 and 19.0~s shorter than Eco-IQD and Eco-Cluster-QD, respectively. Eco-SQD also achieves the lowest mean acceleration RMS of 0.384~m/s$^2$, indicating smoother longitudinal motion.

Overall, these results demonstrate that incorporating the stochastic queue discharge model into eco-driving control can improve energy efficiency and reduce stop-and-go behavior while maintaining competitive travel efficiency. The improvements over the two queue-aware baselines further highlight the benefits of explicitly accounting for queue discharge uncertainty in vehicle trajectory planning.

\begin{table*}
\centering
\caption{Performance comparison over 100 trials with random ego-vehicle departure times (mean $\pm$ standard deviation).}
\label{tab:multi_statistics}
\begin{tabular*}{\textwidth}{@{\extracolsep{\fill}}lccccccc}
\toprule
Method          & Net energy (kJ)      & Saving vs. IDM (\%) & Travel time (s)  & Stops           & Stopped time (s)& Nonstop & Accel. RMS (m/s$^2$) \\
\midrule
IDM             & $1758.6 \pm 150.8$   & ---                 & $454.3 \pm 24.3$ & $5.04 \pm 1.29$ & $78.0 \pm 13.4$ & 0 & $0.696 \pm 0.089$ \\
MPC-ACC         & $1591.2 \pm 83.9$    & $9.19 \pm 4.90$     & $462.2 \pm 28.2$ & $3.52 \pm 0.75$ & $54.3 \pm 7.7$  & 0 & $0.535 \pm 0.045$ \\
SPaT-only       & $1633.0 \pm 94.3$    & $6.86 \pm 4.73$     & $459.5 \pm 26.8$ & $3.39 \pm 1.09$ & $38.4 \pm 11.6$ & 0 & $0.573 \pm 0.045$ \\
Eco-IQD         & $1500.1 \pm 49.3$    & $14.18 \pm 6.68$    & $479.9 \pm 21.7$ & $2.21 \pm 0.80$ & $36.1 \pm 13.1$ & 0 & $0.480 \pm 0.024$ \\
Eco-Cluster-QD  & $1505.5 \pm 53.3$    & $13.94 \pm 5.91$    & $476.7 \pm 24.6$ & $2.47 \pm 0.72$ & $36.2 \pm 13.5$ & 0 & $0.492 \pm 0.027$ \\
Eco-SQD         & $1434.2 \pm 67.0$    & $17.96 \pm 7.04$    & $457.7 \pm 25.6$ & $0.66 \pm 0.50$ & $12.3 \pm 9.7$  & 35& $0.384 \pm 0.046$ \\
\bottomrule
\end{tabular*}
\end{table*}

\section{Conclusion}\label{se:conclusion}
This paper developed a stochastic queue-aware eco-driving framework for CAVs at signalized intersections. A data-driven queue discharge model characterizes heterogeneous startup delays and temporally correlated acceleration uncertainty, while rolling prediction conditions startup distributions on real-time observations. The predicted discharge-time distribution is incorporated into a variable-horizon MPC through risk-aware passage constraints.
The SQD model achieved a green-onset discharge-time MAE of 1.499~s, improving on both calibrated deterministic baselines. With identical vehicle-state feedback, online startup-distribution updating further reduced MAE from 0.769 to 0.649~s and CRPS from 0.492 to 0.429~s. 
In 100 paired random-entry trials along a seven-intersection corridor, Eco-SQD achieved an average energy saving of 17.96\% relative to IDM, compared with 14.18\% for Eco-IQD and 13.94\% for Eco-Cluster-QD. Eco-SQD also reduced the average number of stops to 0.66, versus 2.21 and 2.47 for the two deterministic queue-aware methods, while maintaining a shorter mean travel time. Relative to IDM, its mean travel time increased by 3.4~s, and its acceleration RMS decreased from 0.696 to 0.384~m/s$^2$. Single-intersection experiments showed a nonmonotonic relationship between the prescribed risk level and energy consumption.

Future work will improve predictive uncertainty calibration and evaluate real-time implementation through hardware-in-the-loop experiments and on-road tests under sensing and communication limitations.


%





\ifCLASSOPTIONcaptionsoff
  \newpage
\fi





\bibliographystyle{IEEEtran}
\bibliography{IEEEabrv,Bibliography}

\vfill


\end{document}